\documentclass[11pt,a4paper]{article}
\usepackage[margin=27mm]{geometry}
\usepackage[T1]{fontenc}
\usepackage[utf8]{inputenc}
\usepackage{lmodern,microtype,amsmath,amssymb,amsthm}
\usepackage{booktabs,tabularx,array,enumitem}
\usepackage[hidelinks]{hyperref}
\setlist{nosep}

\newtheorem{definition}{Definition}[section]
\newtheorem{proposition}[definition]{Proposition}

\newcommand{\dom}{\operatorname{dom}}
\newcommand{\Adm}{\operatorname{Adm}}
\newcommand{\Supp}{\operatorname{Supp}}
\newcommand{\Req}{\operatorname{Req}}
\renewcommand{\wp}{\operatorname{wp}}

\newcommand{\im}{\operatorname{im}}
\title{Construction Paths and Scoped Logical Licenses:\\
Admissibility, Alternative Support, and Claim Identity}
\author{Huang Jinghe}
\date{29 October 2026}
\begin{document}
\maketitle
\begin{abstract}
A conclusion does not by itself identify the construction that supports it or the conditions under which that construction remains usable. We develop a path-sensitive account of scoped logical licenses, motivated by a structural theory in which typed materials and their generative relations precede the assessment of claims. The account separates formal derivability, admissibility of a particular construction, and the evidential standing of an empirical claim. Its formal core consists of guarded partial state transformations, alternative supporting paths, and explicitly indexed observations. We establish elementary composition and update results, and characterize when a compressed record can preserve a prescribed family of admissibility queries. Counterexamples show why equal outputs, a union of dependencies, and a historical success flag are insufficient for different kinds of reuse. A resource example distinguishes authorized duplication from independent supply, while an observation example separates a recorded outcome from its explanation. Exhaustive checks of small finite models accompany the proofs. We also specify, without reporting learning results, how experience-dependent license selection could be tested against retrieval and fixed-policy baselines. The contribution is a combined specification of the information that must survive these interfaces, rather than a new classification of logics or a proof of the broader structural theory.
\end{abstract}

\noindent\textbf{Keywords:} construction paths; scoped inference; provenance; resource use; dependency tracking; claim identity
\section{Introduction}

Suppose a system records that a task can be completed. One construction uses a permission to duplicate an available resource; another obtains two independent resources. If the duplication permission is withdrawn, the first construction becomes unavailable, but the task may still be achievable by the second. A record containing only the result loses this distinction. A record containing the union of all dependencies can also lose it: alternatives have been replaced by a conjunction.

This motivates a path-sensitive question: what information must remain available when a conclusion is summarized, reused, or reconsidered? The question concerns more than whether an expression follows in a fixed logic. It also concerns the identity of its materials, the operations used, the conditions of their application, and, for empirical claims, the relation between a formal construction and an observed event.

The motivating structural theory treats a concept as typed structural material with a generative lineage, rather than as a name or a cached value alone. In this account, construction determines the materials, interfaces, and paths on which logical assessment operates. Logic is understood as a license and audit layer over construction: rules specify which additional operations may be invoked and under which conditions. This is a theoretical stance, not a consequence of defining a record format. The formal model below develops a tractable part of it and states where its guarantees end.

The source development moved from a one-dimensional ordering of logical permissions to several audit coordinates: advance use of a result without the requested construction, admission of unused material, repeated use, context permutation, and propagation from contradiction. These coordinates are not assumed to form an exhaustive, independent set or a mathematical lattice. Nor does a rule's formal validity in a chosen calculus depend on whether a person approves of using it. Formal validity, the suitability of that calculus for a task, and authority to execute an action are distinct judgments.

Resource-sensitive logics already examine structural rules; predicate transformers already compose preconditions; truth-maintenance systems already track justifications; and provenance semantics already distinguishes joint and alternative contributions. Our aim is not to rename these contributions. We place them at adjoining interfaces of a single specification and ask what is lost when information sufficient at one interface is treated as sufficient at another.

The paper provides four things. First, it defines admissibility for typed, guarded construction paths and relates its domain to standard precondition composition. Second, it separates alternatives from dependencies within a path and gives precise restrictions under which revocation can be treated monotonically. Third, it characterizes exact compression relative to a family of later queries and gives counterexamples to weaker summaries. Fourth, it separates observation records, explanations, and experience-dependent policy changes. The results are elementary, with explicit hypotheses and small executable checks; they are not a completeness theorem for the structural theory or an empirical demonstration of learning.

\section{Objects and judgments}
\label{sec:objects}

\subsection{Typed materials and generative identity}

A structural material is represented by $m=(\tau,G)$, where $\tau$ is a type and $G$ is a generation record or a declared input anchor. A cached value $v$ may be attached, but equality of cached values is not automatically equality of materials. A collection of materials may be a typed record or graph with specified dependency, constraint, and reference edges. A reference edge need not be a causal generation edge.

The primitive boundary must be explicit. A generation record may terminate at a measured input, a primitive of a formal model, or an interface not expanded at the current resolution. Requiring a generation record does not require an infinite regress or establish that every proposed real-world cause has been identified. For a purely formal object, a declared primitive can suffice within the model. Applying its type to a physical object introduces a further correspondence obligation.

An operator has an input and output signature. It is atomic only relative to the chosen level of description and operator library. A named operation may expand into a path at a finer resolution. We will not assume that a shortest description is unique or that a global shortest construction has been found. Those stronger claims are not needed for the results below.

\subsection{Three judgments}

The first judgment is \emph{formal derivability}, written $E\vdash p:Q$ for a proof $p$ of $Q$ in a fixed environment $E$. Its meaning is supplied by the chosen formal system. A proof using classical principles does not thereby contain an executable decision procedure for every proposition occurring in it. Conversely, a classical proof is not made formally invalid simply because the associated task requests a constructive witness.

The second judgment is \emph{construction admissibility}. It concerns a particular path under a specified state and license configuration. A license can designate an allowed inference schema in a task-specific formal environment, a permission to use a computational operation, or a resource capability. These are typed categories, not interchangeable certificates. An action authorization does not prove a proposition; a proof of a proposition does not itself allocate a physical resource.

The third judgment is \emph{evidential standing}. An empirical claim must refer to objects, conditions, observations, and interpretation procedures. A successful computation in a model does not, without correspondence evidence, show that its premises describe the target situation. We use ``claim identity'' for the indexed content being assessed, not for a claim that every field of a speaker's history changes a proposition's truth conditions. Two differently sourced reports may concern the same proposition; their sources remain different justifications.

These judgments can constrain one another. A task may demand both a checked proof and a current authorization. Their conjunction must be specified, rather than obtained by treating any one successful check as the others.

\subsection{License coordinates and their limits}

The audit coordinates motivate questions rather than a table of universal defaults:
\begin{enumerate}
\item Does the task require a witness or decision that the available derivation does not deliver?
\item Which admitted premises actually participate in the construction, and under what dependency semantics?
\item Can this material be used repeatedly, and does doing so change its resource or evidential status?
\item Is context permutation admissible, and which order-sensitive information must remain?
\item What conclusions, if any, may propagate from conflicting premises in the specified calculus?
\end{enumerate}
The last question is not settled by the observation that two reports appear contradictory. Their referents, definitions, and conditions first need alignment. Refusing explosion is a property of a consequence relation; leaving a factual dispute unresolved is a state of an inquiry. Neither is a substitute for the other.

\section{Guarded construction paths}
\label{sec:paths}

Let $S$ be a declared state space, possibly a disjoint union of typed configurations. A state contains the materials, resource quantities, order information, and versions read by the modeled operations. Let $\lambda\in L$ denote a frozen configuration of licenses. External changes to $\lambda$ during execution are excluded in this section; Section~\ref{sec:updates} treats changes between checks.

\begin{definition}[Guarded operation]
An operation $o$ consists of a deterministic partial transformation $f_o:S\rightharpoonup S$ and a Boolean predicate $g_o:S\times L\to\{0,1\}$. Its guarded interpretation is
\[
F_o^\lambda(s)=
\begin{cases}
f_o(s),&s\in\dom(f_o)\text{ and }g_o(s,\lambda)=1,\\
\text{undefined},&\text{otherwise}.
\end{cases}
\]
Input and output typing is enforced through the domain and range of $f_o$ and the predicates. The transformation is independent of $\lambda$; licenses control availability, not an unrecorded change to the operation's implementation.
\end{definition}

For a finite path $p=o_1;\cdots;o_n$, define $F_p^\lambda=F_{o_n}^\lambda\circ\cdots\circ F_{o_1}^\lambda$. The empty path denotes the identity. Write $\Adm(p,s,\lambda)$ when $F_p^\lambda(s)$ is defined. This definition is exact for the modeled state and guards. Whether those guards correctly express an empirical or normative requirement remains a separate obligation.

For a postcondition $B\subseteq S$, set
\[
\wp_\lambda(p,B)=\{s\mid \Adm(p,s,\lambda)\ \land\ F_p^\lambda(s)\in B\}.
\]
Here finite deterministic paths terminate whenever their steps are defined. This is the corresponding special case of weakest-precondition semantics, not a new program logic; compare Dijkstra~\cite{dijkstra}.

\begin{proposition}[Composition]
\label{prop:composition}
For finite paths $p,q$,
\[
\wp_\lambda(p;q,B)=\wp_\lambda(p,\wp_\lambda(q,B)).
\]
In particular, the admissible initial domain is $D_p^\lambda=\wp_\lambda(p,S)$.
\end{proposition}
\begin{proof}
Membership on the left means that $p$ is defined at $s$, that $q$ is defined at $F_p^\lambda(s)$, and that its result lies in $B$. The latter two conditions say that $F_p^\lambda(s)\in\wp_\lambda(q,B)$, giving exactly the right-hand side. The argument reverses.
\end{proof}

The explicit prefix form is also useful. Put $s_i=f_{o_i}(s_{i-1})$ wherever defined. Then
\[
D_p^\lambda=\{s_0\mid \text{every }s_i\text{ exists and }g_{o_i}(s_{i-1},\lambda)=1\}.
\]
Thus local scope conditions are evaluated on actual intermediate inputs. They cannot in general be intersected as if all operators consumed the initial value. For example, let $f(x)=x+1$ and let $g(y)=1/y$ be defined for $y\ne0$. The composite domain excludes $x=-1$, not $x=0$. Well-typed ports alone also do not guarantee membership in a partial operation's domain.

For a family $\mathcal P$ of paths there are distinct scope questions. The union $\bigcup_pD_p^\lambda$ permits at least one path; the intersection permits every path. Agreement requires both definedness and a declared equivalence of outputs. None of these sets, by itself, establishes a globally maximal scope over an unspecified collection of operators. The author's broader scope formulation motivates these distinctions; this paper proves results for the explicitly given paths and state space.

\section{Alternative support and updates}
\label{sec:updates}

For a goal predicate $B_Q\subseteq S$ and a fixed family $\mathcal P$ of candidate paths, define
\[
\Supp_{\mathcal P}(Q,s,\lambda)=
\{p\in\mathcal P\mid s\in\wp_\lambda(p,B_Q)\}.
\]
The statement $\Supp_{\mathcal P}\ne\varnothing$ means there is a supporting path in the declared family. If $\mathcal P$ is only the set of paths currently recorded, an empty set establishes no recorded support, not impossibility in the full calculus. Search failure or a timeout is likewise not a proof of non-derivability.

\subsection{A positive, static fragment}

Suppose a license configuration is a set $\Lambda\subseteq U$ of present tokens. Assume each operation has a fixed requirement set $R_o\subseteq U$ and a state predicate $a_o$, with
\[
g_o(s,\Lambda)=a_o(s)\land(R_o\subseteq\Lambda).
\]
License tokens are not consumed or created along the path in this fragment. Actual resource consumption can occur in $s$ and must be recorded there. Let $\Req(p)=\bigcup_{o\text{ in }p}R_o$. Call $p$ structurally feasible at $s$ if its unguarded transformations and all its $a_o$ checks succeed from $s$.

\begin{proposition}[Exact support condition in the positive fragment]
\label{prop:positive}
For fixed $s$, let $\mathcal P_Q(s)$ contain precisely the structurally feasible paths in $\mathcal P$ whose result satisfies $B_Q$. Then
\[
\Supp_{\mathcal P}(Q,s,\Lambda)\ne\varnothing
\quad\Longleftrightarrow\quad
\Phi_{Q,s}(\Lambda)=1,
\qquad
\Phi_{Q,s}=\bigvee_{p\in\mathcal P_Q(s)}\ \bigwedge_{u\in\Req(p)}x_u,
\]
where $x_u=1$ iff $u\in\Lambda$. Empty conjunctions are true and empty disjunctions false. After revoking $R\subseteq\Lambda$, a currently supporting path survives exactly when $\Req(p)\cap R=\varnothing$. No newly supporting path is enabled by this removal alone.
\end{proposition}
\begin{proof}
For a structurally feasible path, each guard reduces to its token-membership requirement, so all guards succeed exactly when their union is included in $\Lambda$. Existential choice of a path gives the displayed disjunction. With state and transformations fixed, removal changes only token membership. A path whose requirements were included remains included exactly when none is removed; an unsatisfied positive requirement cannot become satisfied by removal.
\end{proof}

The Boolean formula retains alternatives. If $\Req(p_1)=\{a\}$ and $\Req(p_2)=\{b\}$, the condition is $a\lor b$. Replacing the family by its union produces $a\land b$ and rejects valid support when only one token is present. Replacing it by the intersection produces true and accepts without either token. Choosing a single path is sufficient to justify a particular successful execution, but insufficient to decide whether some alternative remains after that path fails.

This alternative/conjunctive organization is familiar from provenance and justification systems~\cite{green,doyle}. The additional restriction matters: it is an exact description only for this positive fragment at a fixed state. Boolean idempotence $x\land x=x$ does not validate using a consumable resource twice; that effect belongs to the transformations and feasibility checks, not to a timeless token variable.

\subsection{Read footprints and non-monotone conditions}

A more general guard may test absence, thresholds, time, or an issued version. Removing a token can then enable a path. For instance, $g(s,\Lambda)$ may require $r\notin\Lambda$, where $r$ records a revocation. Erasing $r$ changes the guard from false to true. Proposition~\ref{prop:positive} cannot be applied to such a representation. Certificate revocation has long required careful treatment of negative information~\cite{gunter}.

Represent a configuration as a map $\lambda:K\to V$. Each operation has a declared semantic read set $K_o\subseteq K$ such that, for every $s$, agreement of $\lambda$ and $\lambda'$ on $K_o$ implies $g_o(s,\lambda)=g_o(s,\lambda')$. A safe over-approximation is allowed. The set must cover hidden dependencies of called validators, negative tests, and version resolution; a log of names explicitly printed by a successful run is not necessarily such a set. Put $K_p=\bigcup_{o\text{ in }p}K_o$.

\begin{proposition}[Local update invariance]
\label{prop:local}
Keep the initial state, path, and transformations fixed. If $\lambda$ and $\lambda'$ agree on $K_p$, then $F_p^\lambda(s)$ and $F_p^{\lambda'}(s)$ are either both undefined or both defined with the same result.
\end{proposition}
\begin{proof}
At the first step the states agree and the guard reads only coordinates on which the configurations agree. Hence both runs stop or apply the same transformation and reach the same state. Repeat this argument for every step. If one run first becomes undefined, the same local domain or guard condition fails in the other.
\end{proof}

For a finite repository of paths, an inverted index from keys to $K_p$ identifies a sufficient set of paths to reconsider after an update. Unaffected paths retain their result under the proposition's assumptions. Affected paths require reevaluation; membership in the index does not imply failure. The index should cover currently unsuccessful candidates as well as successful ones if updates may enable paths. Discovery of new paths is another operation and is not supplied by this index.

Between a check and an actual action, state or licenses can change. The results authorize reuse of a check only when the relevant snapshot assumptions still hold. An implementation needs an atomic check-and-use operation, a version-checked commit, or an explicit account of intervening changes. This paper does not establish distributed atomicity. A timestamp records a time; it does not prevent a race.

\section{What a summary must preserve}
\label{sec:compression}

Path-sensitive records need not always retain the entire raw history in working memory. The amount of information required depends on the questions that later consumers will ask. This can be expressed without choosing a particular storage implementation.

Let $X$ be a set of concrete records and $\mathcal Q$ a family of query functions $q:X\to Y_q$. Queries may ask for current admissibility, alternative support, resource multiplicity, or provenance distinctions. For a current-admissibility query, a record includes the initial state and frozen configuration, or those parameters are fixed in the query itself. A summary is a map $h:X\to H$.

\begin{definition}[Exact summary for a query family]
A summary $h$ is exact for $\mathcal Q$ if for each $q\in\mathcal Q$ there is a function $\bar q:\im(h)\to Y_q$ such that $q=\bar q\circ h$.
\end{definition}

\begin{proposition}[Query-preserving quotient criterion]
\label{prop:quotient}
The summary is exact iff, for all $x,y\in X$,
\[
h(x)=h(y)\quad\Longrightarrow\quad
q(x)=q(y)\text{ for every }q\in\mathcal Q.
\]
Consequently, equivalence under all queries in $\mathcal Q$ gives the coarsest exact partition of $X$ for those queries.
\end{proposition}
\begin{proof}
If a factorization exists, equal summaries give equal values of every $\bar q$. Conversely, define $\bar q(h(x))=q(x)$. The displayed condition makes this definition independent of the representative. The relation $x\sim_{\mathcal Q}y$ iff every query agrees is an equivalence relation; any exact summary's fibers must be subsets of its equivalence classes. The quotient itself is exact by the same construction.
\end{proof}

This is an elementary factorization criterion, not an algorithm for finding the quotient or a claim of novel information theory. Its use here is to specify a boundary that output-only caching often leaves unstated. If two records have the same conclusion but different admissibility, no function of that conclusion alone can recover the correct admissibility for both. If later queries include new version or resource distinctions, an old exact summary can cease to be exact for the enlarged query family.

The criterion also separates a pointer from the information reachable through it. A content hash may locate a retained record; a consumer that resolves the hash is using the retained record as well as the hash. Exactness is assessed on that whole accessible representation. The hash by itself does not establish that the record's source is truthful, that a physical action occurred, or that its proposed interpretation is correct.

\subsection{Macro reuse}

A path may be packaged as a macro. Output agreement on successful examples is too weak a replacement condition: a macro might return the right answer where the original path is unavailable. A sufficient local condition is equality of guarded partial transformations over the declared input and configuration domain, together with preservation of the provenance queries required by consumers. Under that condition, substitution into a sequential context preserves definedness and result wherever all intermediate states remain in the declared domain, by Proposition~\ref{prop:composition}. Preserving only the final value does not suffice.

Complete raw provenance need not survive every abstraction. What must survive is the information demanded by the declared query family, or a reliable way to retrieve it. Claims of minimality must therefore specify that family and the admissible representations. A shorter name for a long derivation is not a proof that its obligations have disappeared.

\section{Three distinctions exposed by small examples}
\label{sec:examples}

\subsection{Resource identity and alternative construction}

Let a state contain a finite set of available resource identities and a list of deliveries. A delivery operation consumes its specified identities and appends their number to the list. It is undefined if an identity is absent or occurs twice among its input slots. Starting with $\{r\}$, the instruction to deliver $(r,r)$ is therefore unavailable. Writing the same name twice does not create another resource.

Suppose a duplication operation, guarded by license $d$, consumes $r$ and creates distinct resources $r_L,r_R$. The path
\[
\{r\}\xrightarrow{\mathrm{duplicate}_d}\{r_L,r_R\}
\xrightarrow{\mathrm{deliver}(r_L,r_R)}\text{two deliveries}
\]
is available when $d$ is present. Removing $d$ invalidates this path at that state. It does not prove that the delivery goal is impossible: starting with independent resources $\{r,t\}$ permits a different path without duplication. Even at one fixed state, another operation may acquire an independent resource under a different license. The positive support formula must then retain both routes.

This example concerns an operational resource, not an assertion that a mathematical proposition becomes false when an action is forbidden. A reusable proof of $P$ and a consumable capability to perform an action are different types of material. Linear logic provides a formal treatment of controlled weakening and contraction~\cite{girard}; the example specifies the corresponding identity bookkeeping at an execution interface. It does not derive linear logic from a physical metaphor.

\subsection{Permutation of assumptions versus order of actions}

Consider a state $(a,u)$ where $a$ records authorization and $u$ records use. The operation \textsf{authorize} sets $a$ to true. The operation \textsf{use} is defined only when $a$ is true and then sets $u$ to true. At $(\mathrm{false},\mathrm{false})$, \textsf{authorize; use} succeeds while \textsf{use; authorize} is undefined. Their operation multisets are identical.

This is a counterexample to treating execution order as irrelevant. It is not a counterexample to exchange in a proof calculus whose contexts are sets or multisets. Context exchange rearranges the presentation of premises under the calculus's rules. Reordering state-changing operations is a different transformation with different preconditions. An audit must name which transformation is proposed before assigning it a permission.

\subsection{Observation identity and explanatory alternatives}

Write an observation certificate as
\[
 c=(X,T,S_0,M,e),
\]
where $X$ is the reported phenomenon, $T$ a temporal scope, $S_0$ the relevant system condition, $M$ the measurement or interaction interface, and $e$ the evidence reference. This is a record schema; it does not imply that the record is accurate. A formal assertion extracted from it must retain whichever coordinates affect that assertion's content.

For example, let two candidate models produce observations as functions of an interface parameter $m\in\{0,1\}$:
\[
H_1(m)=0,\qquad H_2(m)=m.
\]
The observed value $0$ at $m=0$ is compatible with both. It neither establishes $H_1=H_2$ nor identifies a unique explanation. A measurement at $m=1$ distinguishes these two models, assuming this intervention is available and the measurement interpretation is valid. There may still be other models outside this two-element family.

A record of the phenomenon, a proposed causal explanation, and a validated intervention are consequently different deliverables. Agreement over a tested family of interfaces licenses only that reported agreement. Deleting $M$ and retaining ``the value is zero'' changes the available claim. Conversely, two reports may refer to the same proposition despite having different speakers or evidence references. Source identity is part of provenance; it does not automatically make their asserted contents different propositions.

These distinctions also separate suspension from contradiction. ``Not yet decided because the relevant interface has not been tested'' is a state of inquiry, not by itself a third truth value. A useful suspended record names the unresolved question, the missing input, and the event that would justify revisiting it. Introducing a new formal truth status requires a separately specified semantics.

\section{Checks and an inherited-dependency case}
\label{sec:evidence}

\subsection{Exhaustive checks over small finite domains}

The accompanying standard-library Python script independently compares forward execution with backward preimages, support enumeration with a positive Boolean formula, and existence of a summary decoder with the fiber criterion. It also checks semantic read footprints for every Boolean guard on three configuration bits. Table~\ref{tab:checks} reports the executed finite checks. Undefined transformations are represented by a value outside the state set.

\begin{table}[ht]
\centering\small
\begin{tabularx}{\linewidth}{@{}Xr@{}}
\toprule
Finite domain and comparison & Cases passed\\
\midrule
All pairs of partial maps on three states, all postconditions, each initial state & 98,304\\
All families of requirement subsets of three tokens, configurations, and allowed removals & 6,912\\
All binary summaries and Boolean queries on three records; decoder existence versus fiber condition & 64\\
All Boolean guards on three bits; configuration pairs agreeing on essential coordinates & 2,544\\
\bottomrule
\end{tabularx}
\caption{Executed finite cross-checks. The counts refer to different kinds of cases and are not aggregated into an empirical success rate.}
\label{tab:checks}
\end{table}

The script additionally exercises the dependency-union and dependency-intersection counterexamples, repeated resource identity, noncommuting actions, and enabling by removal under a negative guard. These checks validate the encoded finite examples; they do not exhaust arbitrary state spaces, independently verify the general proofs in a proof assistant, or measure a learning system. The general propositions above have separate mathematical proofs.

\subsection{A proof wrapper does not erase inherited axioms}

A separate, AI-assisted local audit examined a stored Lean dependency graph containing 1,150,004 declaration nodes. Grouping by the recorded project fingerprint, expression hash, printed type, and universe parameters yielded 11 groups with a contrast in \emph{direct} references to symbols in the \texttt{Classical} namespace. This grouping was a candidate filter, not a kernel proof of type equality and not a claim that any theorem required classical principles.

One pair in a common Lean environment illustrates the distinction. The declarations
\begin{quote}\small\ttfamily
OAI.CriticalStrip.Diagram.vacuum\_degree\\
OAI.CriticalStrip.Diagram.vacuum\_degree\_remaining
\end{quote}
were confirmed by a native \texttt{Meta.isDefEq} probe to have definitionally equal types. The first had a direct reference to \texttt{Classical.propDecidable}; the second did not. But the stored internal path was
\[
\texttt{vacuum\_degree\_remaining}
\longrightarrow\texttt{vacuum\_degree}
\longrightarrow\texttt{Classical.propDecidable}.
\]
Native \texttt{\#print axioms} output for both declarations listed
\texttt{propext}, \texttt{Classical.choice}, and \texttt{Quot.sound}.
Lean's axiom inspection follows dependencies transitively~\cite{lean}.

Thus this pair does \emph{not} demonstrate constructive versus classical proofs of the same proposition. It demonstrates that a wrapper without a direct classical reference can inherit that dependency through a referenced declaration. Neither an observed axiom list nor a direct dependency list establishes a minimal axiom basis for the proposition. Another proof may use a different basis.

This case was produced by the Sol implementation instance and read back during manuscript preparation; it is not an independently repeated large-corpus experiment by the manuscript-writing instance. The retained receipt distinguishes direct references, internal inherited paths, native transitive axiom output, same-environment type equality, and unresolved external graph boundaries. The stored graph does not contain every external declaration. Native execution also reported locally modified dependencies. Accordingly, the exact local corpus result is reported as an illustrative audit with a retained receipt, not as a benchmark reproducible from an unqualified upstream commit. No corpus-level learning claim or comparative accuracy estimate follows from it.

For a portable check of the same wrapper phenomenon, the ancillary file \texttt{Wrapper.lean} contains two small declarations: one invokes \texttt{Classical.em}, and the other invokes the first declaration. Executing it with Lean 4.34.1 during manuscript preparation produced the same three-axiom list for both and confirmed definitionally equal types. This is a separate synthetic illustration, not a reproduction of the corpus scan. It imports only Lean itself; its source and observed output are included.

The counterexample is useful even with that limitation: a training label obtained by reading only direct references would assign the wrong inherited-dependency label to the wrapper. A learner trained on such labels could improve its measured score while learning the wrong target. Qualification of the target must therefore precede a learning experiment.

\section{A testable learning question}
\label{sec:learning}

The proposed learning question is whether an agent can acquire reusable conditions for \emph{when a construction path is admissible}, rather than merely retrieve a previous answer. The current paper supplies a target specification and counterexamples. It reports no trained learner, autonomous query behavior, or persistent learning result.

A first experiment can restrict itself to resource duplication in a finite domain. An episode presents typed resources, a goal, and a configuration. Available decisions include selecting a path, querying a past episode, or declining an unavailable action. Ground-truth admissibility is determined by an explicit evaluator whose resource and license rules are held fixed during the comparison. The evaluator's designer-supplied rules must not be described as rules learned by the agent.

Three outcomes require separate measurement:
\begin{enumerate}
\item \emph{Access}: did the agent actually receive the selected record, with identity and cost recorded?
\item \emph{Use}: did changing relevant record content change the subsequent decision under an otherwise matched setup?
\item \emph{Persistence}: after the query interface is removed, does the updated agent retain a useful rule on held-out constructions, and does removal of that update remove the advantage?
\end{enumerate}
A successful retrieval is not a positive result for all three. Comparing only agents that voluntarily queried would also confound query selection with the effect of the retrieved content. Controlled content interventions should therefore be reported separately from autonomous selection behavior.

Useful controls include a fixed policy, an answer cache, a typed retrieval baseline, irrelevant records, and a no-experience condition. Held-out cases should vary resource names, goal presentation, and construction paths without silently changing the target semantics. Evaluation must measure both invalid actions and legitimate tasks completed; refusing everything cannot count as successful scope learning. Query costs, search costs, and update costs belong in the account. The admissible hypothesis grammar must be declared, including whether an agent can only choose among host-written rules or can propose a new rule that is then checked.

The inherited-dependency case suggests a later transfer challenge: recognizing that a dependency survives a wrapper even when it disappears from the immediate slice. It is not an appropriate claim of generalization until training data, external dependencies, target labels, and held-out boundaries have been controlled. A small resource experiment need not pretend to solve unrestricted proof search or learn a new logic.

\section{Relation to established methods and limitations}

The components have established antecedents. Guarded commands and weakest preconditions supply the composition discipline~\cite{dijkstra}. Linear logic makes structural rules such as contraction and weakening explicit rather than universally available~\cite{girard}. Truth-maintenance systems retain justifications and revise supported beliefs when dependencies change~\cite{doyle}. Provenance semirings distinguish alternative derivations from jointly used inputs~\cite{green}. Revocation studies the effect of negative authorization information~\cite{gunter}. The present formulation combines these concerns around a construction record, while keeping their distinct meanings visible. Its propositions are elementary consequences of the specified model, not replacements for those theories.

The intended contribution is an interface-level synthesis with falsifiable failure conditions: a system must not identify a conclusion with its support, direct references with inherited dependencies, or observed agreement with universal permission. The query-preserving criterion states exactly what a chosen abstraction must retain. It does not calculate a globally optimal representation, prove all relevant queries decidable, or establish an independent five-dimensional lattice of logics.

There are further restrictions. The execution model uses finite sequential paths and deterministic partial transformations. Nondeterminism, concurrency, probabilistic evidence, and evolving permissions during execution require extensions and explicit semantics. Type correctness alone does not ensure factual adequacy, resource availability, or authorized execution. Read footprints are assumptions to be justified; an incomplete footprint invalidates the local-update guarantee. A provenance record can itself be mistaken, and a formally checked theorem can be interpreted incorrectly as a statement about a physical system.

The broader structural-theory thesis treats logical operations as scoped constructions arising within structured relations. The formal results here establish properties of one explicit record-and-execution model. They do not prove that every physical, cognitive, or social process has that representation, nor that constructive reasoning is an absolute foundation beneath all other logics. Those stronger claims require their own arguments. Preserving this separation allows the structural thesis to generate concrete tests without treating those tests as confirmation of the entire thesis.

\section{Conclusion}

A usable conclusion has more than a value: there is a construction path, a scope in which the path is admissible, a family of possible supports, and a specified claim. Making these coordinates explicit yields tractable composition and update rules. It also reveals where apparently harmless compression changes the question being answered. Alternative support cannot in general be replaced by a flat dependency set; a proof wrapper cannot erase inherited axioms; an observed output cannot supply its own missing scope. These are concrete obligations for a future system that learns when its own constructions are licensed.

\section*{Authorship, source lineage, and AI assistance}

Huang Jinghe is the sole human author and is unaffiliated. The paper develops her structural-theory research, including the distinction between concept and entity domains, typed generation paths, operator scope, structural compression, and observation-interface-dependent claims. The author supplied the central research direction and commissioned the manuscript and submission.

The source manuscripts are not a single unchanging text. Essay 190 proposed a more hierarchical account of logics; essay 191 revised that account toward multiple scoped permissions. A retained author correction records that the initial ``license grid'' organization was introduced by a Claude-assisted critique, not originated by Huang Jinghe. Subsequent model-assisted formalizations and examples must not be retroactively attributed entirely to either the author or one model. Table~\ref{tab:contributions} records the specific assistance used here.

\begin{table}[ht]
\centering\small
\begin{tabularx}{\linewidth}{@{}p{0.23\linewidth}X@{}}
\toprule
Contributor / tool & Specific contribution\\
\midrule
Huang Jinghe & Original structural-theory concepts, research questions, source corrections, project direction, and human authorship.\\
Claude-assisted source dialogue & Initial license-grid organization in the revision of the earlier hierarchy; not an independently established mathematical lattice.\\
Sol implementation instance & Earlier Metadata formalization and essay integration; dependency-bridge implementation and the Lean audit reported in Section~\ref{sec:evidence}.\\
Astra writing instance & English drafting, present guarded-path and summary formulation, elementary proofs, finite-check script, literature checking, document preparation, and submission assistance.\\
\bottomrule
\end{tabularx}
\caption{Contribution provenance. Model instances are tools and are not listed as authors.}
\label{tab:contributions}
\end{table}

Generative AI was used substantially in conceptual dialogue, formalization, code, and writing. The manuscript is submitted under the human author's name and responsibility; AI use does not establish correctness or replace source verification. The general results have written proofs, the finite checks have executable artifacts, and the local dependency case has a separately identified evidential status. The source notes are unpublished research materials~\cite{huangnotes}; private conversations and local account information are not part of the public submission.

\section*{Artifact availability}
The ancillary directory contains \texttt{finite\_checks.py} and its recorded \texttt{finite\_results.json}. Run \texttt{python3 finite\_checks.py} with a standard Python 3 installation. The separate \texttt{Wrapper.lean} and \texttt{wrapper\_output.txt} illustrate inherited axioms; run \texttt{lean Wrapper.lean} with Lean 4.34.1 installed. These checks require no credentials or private corpus. They support the finite checks and counterexamples, not independent reproduction of the large local Lean inventory.

\end{document}